\documentclass[10pt,twocolumn,reqno,amsmath,amssymb,aps,prb]{revtex4-2}

\usepackage{graphicx}
\usepackage[justification=justified, singlelinecheck=false]{caption}
\usepackage[justification=justified]{subcaption}
\usepackage[dvipsnames]{xcolor}

\usepackage{hyperref}
\usepackage{xcolor}
\usepackage{leftindex}

\usepackage{dcolumn}
\usepackage{bm}

\begin{document}

\preprint{APS/123-QED}

\title{Phase dependent optical response of hybrid cavity magnonical system}%

\author{K. Farooq$^{1,2}$}
\altaffiliation[Corresponding author:]{  farooq.khan@buitms.edu.pk}

\author{Rob den Teuling$^1$}

\author{Yaroslav M. Blanter$^1$ \vspace{3mm}}

\affiliation{${}^1$ \hspace{-3mm} Kavli Institute of Nanoscience, Delft University of Technology, Lorentzweg 1, 2628 CJ, Delft, The Netherlands. }%

\affiliation{${}^2$ \hspace{-3mm} Department of Physics, Balochistan University of Information Technology, Engineering and Management Sciences Quetta 87300, Pakistan,\hspace{-2mm} \vspace{2mm}}

\date{\today}

\begin{abstract}
Although phase coherence is fundamental to quantum mechanics, the role of relative coupling and drive phases has received comparatively little attention in cavity magnonics. Here, we investigate the phase-dependent response of a hybrid cavity-magnonic system consisting of a microwave cavity coupled to an yttrium iron garnet sphere. We calculate the absorption and dispersion spectra as functions of the relative phases of the input fields, considering small mechanical-drive amplitudes. We show that interference among the cavity magnon, magnon mechanical, and cavity probe excitation pathways controls the spectral position of an uncoupled mode. In particular, the probe-transmission spectrum is governed by the combined relative phase of the applied fields, enabling the response to be tuned from perfect absorption to pronounced amplification. These results identify coupling-phase engineering as an important component for the accurate modeling and design of cavity-magnonic devices.

\end{abstract}


\maketitle


\section{introduction}
Cavity magnonics studies the interaction between microwave cavity photons and magnons, the quanta of collective spin excitations. A typical cavity-magnonic system consists of a ferromagnetic material placed inside a microwave cavity where the interaction between the cavity field and magnons gives rise to hybrid excitations known as cavity magnon polaritons \cite{rameshti2022cavity, yuan2022quantum}. Moreover, experimental studies have demonstrated the feasibility of coupling magnons to phonons \cite{PhysRevB.93.144420}, superconducting qubits \cite{lachance2020entanglement}, microwave photons \cite{hou2019strong,tabuchi2014hybridizing}, and optical photons \cite{hisatomi2016bidirectional,osada2016cavity,liu2016optomagnonics}. These coupling mechanisms have enabled the exploration of coherent interactions beyond the strong-coupling regime \cite{bourcin2023strong,hisatomi2016bidirectional}, dissipative coupling and level attraction \cite{gardin2025level,harder2018level,bourcin2024level,hao2025selectively}, and nonreciprocal phenomena \cite{zhao2021phase,rao2021interferometric,zhang2020broadband,liao2025tunable}.

Cavity-magnonic systems constitute a versatile platform for exploring fundamental physics and developing quantum technologies. In particular, the coupling of magnons to microwave and optical photons offers a promising route toward nonlinear devices, including magneto-optic modulators \cite{PhysRevB.93.174427}. Previous studies have investigated efficient cooling and amplification \cite{soykal2010strong,huebl2012high,zhang2014strongly,bai2016control,goryachev2014high}, magnetically induced transparency (MIT) \cite{PhysRevE.105.014701}, and applications in noise-based thermometry, sensing, transduction, and information processing \cite{lachance2019hybrid,zhang2015magnon,rameshti2022cavity}. Collectively, these advances may facilitate the development of next-generation spintronic devices \cite{flebus20242024,chumak2022advances}, including microwave sources \cite{wang2021magnonic,wu2024wideband,xu2023magnonic} and microwave-to-optical transducers \cite{haigh2016triple,liu2022two,lu2024magnon,sobolewski2001magneto,pintus2022integrated,xu2020magnon,zhang2016optomagnonic,han2021microwave}.

The relative phase between coherent drives provides an additional degree of control over hybrid quantum systems by governing interference between distinct excitation pathways. In cavity optomechanics, such phase-sensitive interference has been exploited to control optomechanically induced transparency (OMIT) and amplification \cite{jia2015phase}. Related studies have examined the amplification of vibrational resonance under weak-force driving \cite{wu2024weak}, antiresonance phenomena \cite{fu2025vibrational}, and amplification in non-Markovian environments modeled by ensembles of oscillators \cite{li2026amplification}. These concepts have  been recently extended to magnonic platforms, where optomagnonically induced transparency and absorption have been demonstrated experimentally in a cavity-optomagnonic system \cite{wu2026optomagnetically}.

Motivated by these developments, we investigate a hybrid cavity-magnonic system consisting of a microwave cavity with a moving mirror, supporting the mechanical modes and a magnetic sphere YIG (yttrium iron garnet) as a target material because it has the best magnetic quality and magnon modes.  We investigate how independent control of optical and mechanical degrees of freedom affects the quantum interference and modifies the transmission properties of the cavity. The system is subject to a strong control microwave field and a weak probe field. The control field resonantly drives the hybridized cavity magnon mode, while an additional weak coherent field directly excites the mechanical resonator, allowing the role of mechanical coherence to be investigated. Such a system could be realized through minor modifications to existing experimental platforms. We focus on the phase-dependent behavior of transparency, absorption, and amplification. These phenomena originate from quantum interference between two coherent excitation pathways. Consequently, the transmission and absorption of the probe field depend on the relative amplitudes and phases of the applied fields. By adjusting the control field and the coherent drive applied to the mechanical resonator, the probe response can be continuously tuned from near-perfect absorption to pronounced amplification. In particular, constructive and destructive interference between the two excitation pathways produces absorption and transparency windows, respectively. Our results demonstrate the potential of hybrid cavity-magnonic systems for controlling dispersion and group velocity, thereby opening avenues for phase-controlled switching and signal storage in quantum technologies.

The Article is organized as follows. Section \ref{sec:theory} introduces the theoretical model and  Hamiltonian of the system. Section \ref{sec:dynamics of the system} presents the dynamical and steady state solutions of the system. The phase-dependent results are given in Section \ref{sec:phase dependance}. Section \ref{sec:conclusions} contains a summary and discussion.

\section{Hamiltonian}\label{sec:theory}

The cavity magnomechanical (CMM) hybrid system is schematically shown in Fig. \hyperlink{fig1}{1}.
\vspace{-1cm}
\begin{figure} [h] \label{fig1}
{\includegraphics[width=1\columnwidth, height=0.8\columnwidth]{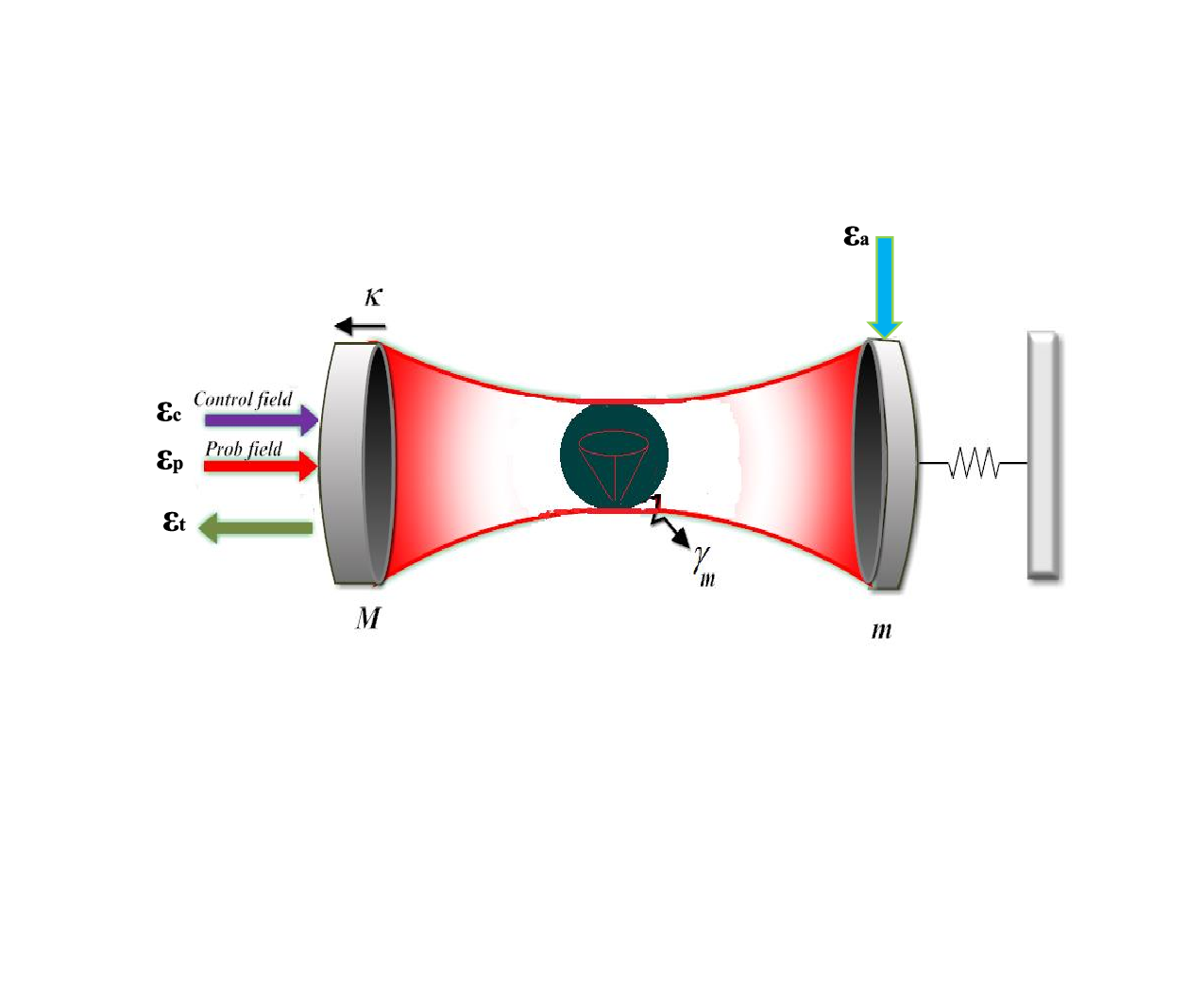}}
\vspace{-2cm}
\caption{\small Hybrid  magnomechanical system containing YIG in a Fabry-Perot cavity. The cavity has a fixed massive and an oscillating mirror coupled to the cavity field. The hybrid system is  driven by microwave coupling field of frequency $\omega_c$ and a weak probe field of $\omega_p$. In order to excite the mechanical resonator and study the role of the resonator on the system,  an additional weak coherent driving field with frequency $\omega_a$ and amplitude $\varepsilon_a$ is applied. The optical cavity damping rate is given by $\kappa$ and magnonic damping by $\gamma_m$. }
\end{figure}
\noindent
The hybrid system is a microwave cavity with one end mirror of mass $M$, which is fixed and massive. The other mirror of mass $m$ is lighter and allowed to oscillate. The system is  driven by a microwave field of frequency $\omega_c$, and a weak probe field of $\omega_p$. In order to excite the mechanical resonator and study its role, an additional weak coherent driving field with frequency $\omega_a$ and amplitude $\varepsilon_a$ is applied.  In most systems experimentally investigated in the framework of microwave cavity optomechanics, cavity magnonics, and magnomechanics, the frequencies of microwave cavity and of magnons lie in the GHz range and can be tuned into resonance, whereas the frequency of mechanical vibrations is in the kHz range or lower, so that their coupling to cavity and magnons is parametric \cite{rameshti2022cavity}. Here, we aim at the description of this situation. Experimentally,  the systems with additional mechanical drive may be realized through piezoelectric electromechanical coupling or in optomagnonic platforms, as considered in Ref. \cite{liao2023tunable}. We consider a single mechanical mode of the oscillating mirror, whose damping rate is denoted by $\gamma_b$. The Hamiltonian describing the hybrid magnomechanical system in the frame rotating with the drive field can be written in the form

\begin{equation} \label{1}
\begin{aligned}
H= & \hbar\Delta_{0}\hat c^\dag\hat c+\hbar\omega_{b}\hat b^\dag\hat b+\hbar\omega_{m}\hat m^\dag\hat m+\hbar g(\hat c^\dag\hat m+\hat c\hat m^\dag) \\
&-\hbar g_o \hat c^\dag\hat c( \hat b^\dag+\hat b) +i\hbar\varepsilon_c(\hat c^\dag -\hat c) \\
& +i\hbar(\varepsilon_p\hat c^\dag e^{-i\omega_a
t}-\varepsilon_p^*\hat c e^{i\omega_a t})\\
&+i\hbar(\varepsilon_a\hat b^\dag e^{-i\omega_a
t}-\varepsilon_a^*\hat b e^{i\omega_a t}).
\end{aligned}
\end{equation}
The first term in Eq. (\hyperref[1]{1}) is the free Hamiltonian of the  cavity field, where $\hat c^\dag$ and $\hat c$ are the creation and annihilation operators, respectively, for the cavity field. The second term is the free Hamiltonian of the  mechanical oscillator with $\hat b^\dag$ and $\hat b$ the creation and annihilation operators, respectively. The third term is the free  Hamiltonian for the YIG sphere where $\hat m^\dag$ and $\hat m$ are the magnon creation and annihilation operators, respectively. In the case of weak driving by the external field, the number of collective spin excitations is small compared to the total spin number. In this limit the spin operators $\sigma=(\sigma_x,\sigma_y,\sigma_z)$ can be approximated by the boson creation and annihilation operators $m^{\dagger}$ and $m$ using the Holstein-Primakoff approximations $m^\dag\approx\sum_i^n \frac{\sigma_- ^{(i)}}{\sqrt2S}$ and $m\approx\sum_i^n \frac{\sigma_+ ^{(i)}}{\sqrt2S}$. Here, $S = Ns$ is the total spin number of the corresponding collective spin operator, with \(N\) the total number of spins with $s=\frac{5}{2}$ for YIG.
The cavity resonance frequency is $\omega_0 $, and in the rotating frame the cavity detuning is given by $\Delta_0=\omega_0-\omega_c$ whereas $\delta=\omega_p-\omega_c$ is the detuning between the control and probe fields. We take $\delta=\omega_a$ which not only simplifies the system's description, but also allows us to study the triple mode resonance conditions, guaranteeing that the driving mode gradually reaches the mechanical oscillating frequency. The fourth term shows the interaction between the cavity field and magnons, with coupling strength $g$. The fifth term is the interaction between the movable mirror $m$ and the cavity field, with coupling  $g_0$. The sixth and seventh terms are the control field and probe field interacting with cavity field, respectively. The last term is the external mechanical driving field.
Here $\omega_c$  is the driving frequency with $\varepsilon_c=\sqrt{\frac{\kappa P}{\hbar\omega_c}}$, where P is the microwave driving power.  
The interaction between the cavity field and magnons is the magnetic dipole interaction and given by $g$. In this system the magnomechanical interaction is enhanced by directly driving its magnon mode via the microwave driving field.

\section {Dynamics of the system and steady state solution} \label{sec:dynamics of the system}

To  calculate the operator dynamics we use the Langevin  equations considering dissipation processes, which read
\begin{equation} \label{2}
\begin{aligned}
 \frac{d \hat c}{d t} = & i \Delta_0 \hat c+ig_0\hat c(\hat b+\hat b^ \dag)+\varepsilon_c \\
 & +\varepsilon_p{e}^{-i\omega_at}-\frac{\kappa}{2}\hat c  -ig\hat m +f, \\
 \frac{d \hat b}{d t}= & -i  \omega_b \hat b+ig_0\hat c^ \dag c-\frac{\gamma_b}{2}\hat b +\varepsilon_a e^{-i\omega_a t} +\zeta, \\
\frac{d \hat m}{d t}= & -i \omega_m \hat m-ig\hat c-\frac{\gamma_m}{2}\hat m .  \\
\end{aligned}
\end{equation}
In Eq.(\hyperref[2]{2}) the noise operators \(f\) and \(\zeta\) are zero-mean and are added phenomenologically.  The dynamics of the expectation values of the system's operators, if we approximate the average product by the product of averages, reads,
\begin{equation} \label{3}
\begin{aligned}
    \frac{d \langle\hat  c\rangle}{d t} = & i \Delta_0 \langle\hat c\rangle+ig_0\langle\hat c\rangle\langle(\hat b+\hat b^ \dag)\rangle+\varepsilon_c \\
    & +\varepsilon_p{e}^{-i\omega_at}-\frac{\kappa}{2}\langle\hat c\rangle  -ig\langle\hat m\rangle,\\
    \frac{d \langle\hat b\rangle}{d t} = & -i \omega_b \langle\hat b\rangle+ig_0\langle\hat c^ \dag c\rangle-\frac{\gamma_b}{2}\langle\hat b\rangle +\varepsilon_a e^{-i\omega_a t},  \\
    \frac{d \langle\hat m\rangle}{d t}= & -i \omega_m \langle\hat m\rangle-ig\langle\hat c\rangle-\frac{\gamma_m}{2}\langle\hat m\rangle.  \\
\end{aligned}
\end{equation}
The general solutions of  full non-linear equations Eq. (\hyperref[3]{3}) are complex in nature. We therefore consider specifically the  case of $|\varepsilon_a|$, $|\varepsilon_p|$ $\ll$ $|\varepsilon_c|$, which one can linearize, as we do later on.
First we  consider strong driving and assume the other fields to be weak, such that $|\varepsilon_a|$, $|\varepsilon_p|$ $\mapsto$ 0. We can then obtain  the steady state solutions in the form of

\begin{equation}
\begin{aligned}
c_s= & \frac{-igms+\varepsilon_c}{\frac{\kappa}{2}+i\Delta},\\
m_s= & \frac{-igc_s}{\frac{\gamma_m}{2}+i\omega_m},\\
b_s= & \frac{ig_0|c_s|^2}{\frac{\gamma_b}{2}+i\omega_b}.\\
\end{aligned}
\end{equation}

Here, $\Delta=\Delta_0-g_0(b_s+b_s^*)$ denotes the effective detuning between the cavity field and the control field, including
the frequency shift caused by the mechanical  motion; $b_s^*$ is the complex conjugate of $b_s$. In the red sideband regime, we can use the approximation $\Delta\approx\omega_b$, i.e., the effective detuning is equal to the mechanical mode. Under ideal circumstances where no photons are lost and removing driving field at saturation, i.e. at the balance conditions and taking $\kappa=0$ and $\varepsilon_c=0$. In this case, $\omega_b^2|c_s|^2=g^2|m_s|^2$ shows the energy balance even if it mutual exchange and locked by mechanical frequency and the coupling. One can see that the steady state photon and magnon numbers are locked by the mechanical frequency and coupling rate. Furthermore, assuming no magnonic damping (\(\gamma_m=0\)) and removing the external drive (\(\varepsilon_c=0\)),  we obtain  $g^2|c_s|^2=\omega_m^2|m_s|^2$ and $\omega_b^2\omega_m^2=g^4$, i.e., the product of the squares of mechanical and magnonic modes simply  equals to  the fourth power of the coupling. This leads to the conditions that   $\omega_b=\omega_m$, guaranteeing  $\omega_b=\omega_m=g$. In this ideal situation, all three modes hybridize perfectly, which we call the triple resonance condition. Here, the mechanical oscillator behaves similarly to one in the magnetostrictive case i.e the direct interaction between magnons and phonons.

To analyze the phase-dependent system and linearize the nonlinear equations above, we decompose each operator as \(\hat{o}=o_s+\delta\hat{o}\), where \(o_s\) denotes its steady-state mean value and \(\delta\hat{o}\) the fluctuation about that value. To calculate the probe field amplitude, we take the corresponding operators as the sum of its quantum fluctuations and omit the small nonlinear terms. The resulting equations read
\thispagestyle{empty}
\begin{equation} \label{5}
\begin{aligned}
\delta\dot{  c} = & -(\frac{\kappa}{2}+i \Delta) \delta c-ig\delta m+iG( \delta b+\delta b^ \dag)\\
& +\varepsilon_p{e}^{-i\omega_at}, \\
\delta\dot{  b} = & -(i \omega_b+ \frac{\gamma_b}{2})\delta b+i G^*\delta c+i G\delta c^ \dag \\
& +\varepsilon_a e^{-i\omega_a t}, \\
\delta\dot{  m} = & -(i \omega_m+\frac{\gamma_m}{2})\delta m-ig\delta c, \\
\end{aligned}
\end{equation}
where $G = g_0c_s$ (and $G^* = g_0c_s^*$) is the effective  optomechanical coupling strength.

We now move into the rotating frame with frequency $\omega_a$. We use  $\delta \tilde{c}={\delta c}e^{-i\omega_at}$, $\delta \tilde{b}={\delta b}e^{-i\omega_at}$, and $\delta \tilde{m}={\delta m}e^{-i\omega_at}$. In addition, we assume the cavity is driven by a control field at the mechanical sideband with $\Delta=\omega_m$, so that the system
is operating in the resolved sideband regime and  one can ignore the fast oscillating terms. Within the rotating-wave approximation we obtain the following  equations,

\begin{equation} \label{4}
\begin{aligned}
\delta\dot{ \tilde{ c}}= & (i \Delta_1-\frac{\kappa}{2}) \delta \tilde{c}-ig\delta \tilde{m}+iG \delta \tilde{b}+\varepsilon_p , \\
\delta\dot{ \tilde{ b}}= & (i \Delta_2- \frac{\gamma_b}{2})\delta \tilde{b}+i G^*\delta \tilde{c}+\varepsilon_a ,  \\
\delta\dot{  \tilde{m}}= & (i \Delta_3-\frac{\gamma_m}{2})\delta \tilde{m}-ig\delta \tilde{c},  \\
\end{aligned}
\end{equation}
where the detunings read $\Delta_1=\omega_a-\Delta$,  $\Delta_2=\omega_a-\omega_b$, and $\Delta_3=\omega_a-\omega_m$.

Steady-state solutions of the  system's operator can be obtained by setting the time-derivative in Eqs. (\hyperref[4]{4}) to zero,

\begin{equation}
\label{eq:7}
\begin{aligned}
(i\Delta_1-\tfrac{\kappa}{2})\delta\tilde{c}
    -ig\delta\tilde{m}
    +iG\delta\tilde{b}
    +\varepsilon_p
    &= 0, \\
(i\Delta_2-\tfrac{\gamma_b}{2})\delta\tilde{b}
    +iG^*\delta\tilde{c}
    +\varepsilon_a
    &= 0, \\
(i\Delta_3-\tfrac{\gamma_m}{2})\delta\tilde{m}
    -ig\delta\tilde{c}
    &= 0.
\end{aligned}
\end{equation}
leading to steady-state amplitude of the operators in the form of

\begin{equation} \label{8}
\begin{aligned}
\delta \tilde{c} & =\frac{i GB \varepsilon_a+\varepsilon_pBC}{ABC+g^2C+B|G|^2}, \\
\delta \tilde{b} & =\frac{i G^*\delta \tilde{c}+\varepsilon_a}{( \frac{\gamma_b}{2}-i \Delta_2)} ,  \\
\delta \tilde{m} & =\frac{-ig\delta \tilde{c}}{(\frac{\gamma_m}{2}-i \Delta_3)} .  \\
\end{aligned}
\end{equation}
Here $A=\frac{\kappa}{2}+i(\Delta-\omega_a)$, $B=\frac{\gamma_m}{2}+i(\omega_m-\omega_a)$, and $C=\frac{\gamma_b}{2}+i(\omega_b-\omega_a)$

\section {PHASE-DEPENDENT OPTICAL RESPONSE PROPERTIES FOR THE PROBE FIELD}\label{sec:phase dependance}
We now study the output response of the hybrid system which can be derived by the input-output theory. The effective susceptibility $\varepsilon_t$ is defined through the output probe field by the following equation

\begin{equation}\label{a_T}
\varepsilon_1={\kappa}\frac{{\delta\tilde{c}}}{\varepsilon_p}-1,
\end{equation}
which is a complex response function. Its real and imaginary parts characterize the absorptive and dispersive responses of the cavity to the probe field, respectively. Straightforward calculations  give \(
\varepsilon_t=\varepsilon_1+1 \), which leads to

\begin{widetext}
\begin{equation}\label{10}
\varepsilon_t=\frac{\kappa(iG(\frac{\gamma_m}{2}+i(\omega_m-\omega_a))|\frac{\varepsilon_a}{\varepsilon_p}|e^{i\phi}+ (\frac{\gamma_m}{2}+i(\omega_m-\omega_a)(\frac{\gamma_b}{2}+i(\omega_b-\omega_a)))}{(\frac{\kappa}{2}+i(\Delta-\omega_a))(\frac{\gamma_m}{2}+i(\omega_m-\omega_a)(\frac{\gamma_b}{2}+i(\omega_b-\omega_a))+g^2 (\frac{\gamma_b}{2}+i(\omega_b-\omega_a))+ (\frac{\gamma_m}{2}+i(\omega_m-\omega_a))|G|^2}.
\end{equation}
\end{widetext}

To study the phase-dependent response of the hybrid system, we consider the probe field $\varepsilon_p=|\varepsilon_p|e^{i\phi_p}$  and the driving field in the form $\varepsilon_a=|\varepsilon_a|e^{i\phi_a}$.  The phase difference (detuning) $\phi=\phi_a-\phi_p$ is the main factor for the phase-sensitive interference between the fields. Here, it should be noted that the effective  coupling $G$ is also imaginary and induces synchronization of the quantities under certain conditions \cite{harder2018level}. On the other hand, at resonance, $\omega_a=\omega_b$. As assumed above, the frequency $\omega_a$ also satisfies $\omega_a=\delta$, where $\delta=\omega_p-\omega_c$ denotes the detuning between the driving and probe fields.

On the right-hand side of Eq. (\hyperref[10]{10}), the first term in the numerator accounts for the overall response of the system. We focus on the amplitude and phase of the system, which are present in the first term, and  consider three cases; (i) $|\frac{\varepsilon_a}{\varepsilon_p}|<1$, (ii) $|\frac{\varepsilon_a}{\varepsilon_p}|=1$, and (iii) $|\frac{\varepsilon_a}{\varepsilon_p}|>1$, i.e., the magnitude of the driving amplitude smaller, equal, or greater than the magnitude of the probe amplitude, respectively.

In Eq. (\hyperref[10]{10}), the real ($Re[\varepsilon_t]$) and imaginary ($Im[\varepsilon_t]$) parts represent the absorption and dispersion, respectively. The absorption spectrum of the probe field is assumed to be resonant or equal to the frequency of the mechanical drive, which is guaranteed by the resonance conditions, and given as a function of $\delta/\omega_b$. We use the experimental values of $\kappa/2\pi=0.9$ MHz, $\omega_m/2\pi=9$, MHz $g/2\pi=1$ MHz, $G/2\pi=1.2$ MHz, $\gamma_m=0.1$ MHz, and $\gamma_b=100$ Hz \cite{sciadv.1501286,PhysRevLett.121.137203,liao2023tunable,ullah2020tunable} .

\begin{figure} [h] \label{fig2}
{\includegraphics[width=0.9\columnwidth, height=0.6\columnwidth]{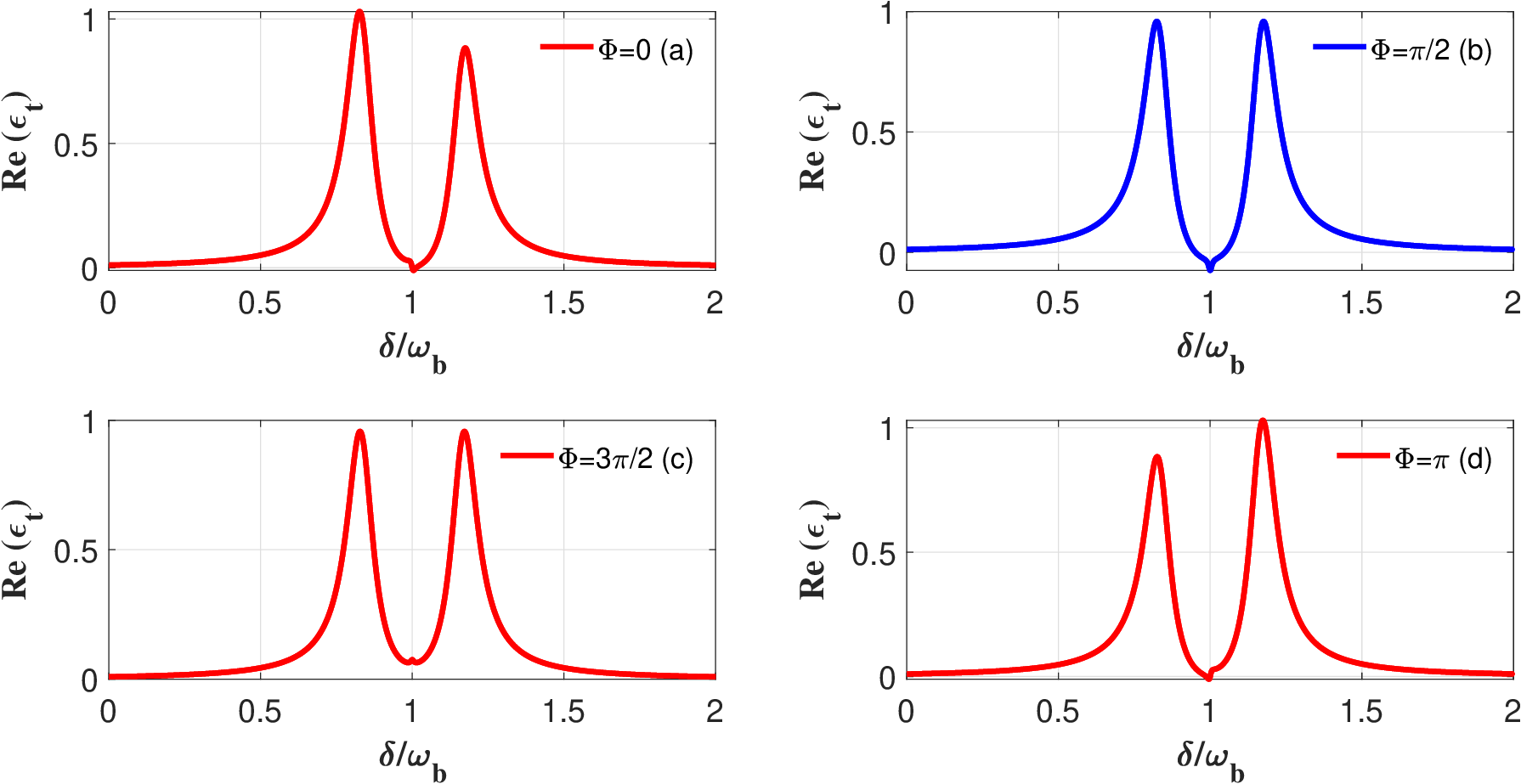}}
\caption{The real part of Eq.(\hyperref[10]{10}) for $|\frac{\varepsilon_a}{\varepsilon_p}|=0.1$, with $\kappa/2\pi=0.9MHz$,$\omega_m/2\pi=9MHz$ $g/2\pi=1MHz$, $G/2\pi=1.2MHz$ $\gamma_m=0.1MHz$, $\gamma_b=100Hz$. }
\end{figure}

Fig. \hyperref[fig2]{2} shows the absorption spectrum of the output field for $|\varepsilon_a/\varepsilon_p|<1$ and several values of the relative phase.

\noindent
In this regime, MIT emerges at resonance: the characteristic Lorentzian peak splits into two symmetric separated by a transparency dip centered at resonance. In this regime magnon-photon coupling results in constructive interference and the absorption is negligibly small. The system behaves similar to  electromagnetically induced transparency (EIT) or OMIT.

\begin{figure} [h] \label{fig3}
{\includegraphics[width=0.9\columnwidth, height=0.6\columnwidth]{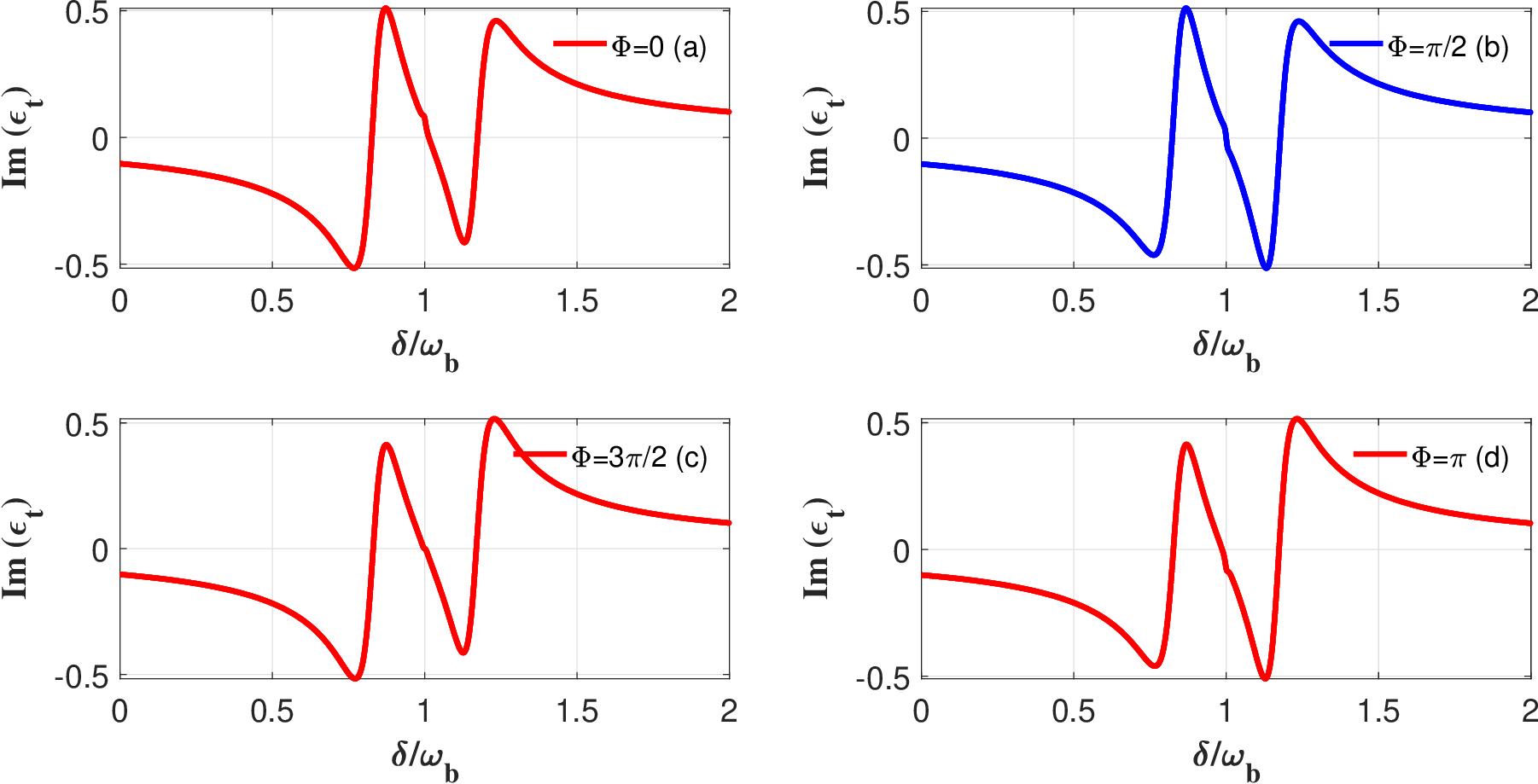}}
\caption{The imaginary part of Eq.(\hyperref[10]{10}) for $|\frac{\varepsilon_a}{\varepsilon_p}|=0.1$. The remaining parameters are as in Fig \hyperref[fig2]{2}.}
\end{figure}

Fig. \hyperref[fig3]{3} shows the dispersion for the same parameters.

\noindent
In the first case the hybrid system shows the usual induced transparency which has frequently been studied in optomechanics and magnomechanics \cite{sciadv.1501286,ullah2020tunable,farooq2019optomechanically}. Commonly, in  optomechanical systems the OMIT has a sharp peak due to the interference effect, but here we obtained asymmetrical two broad peaks, shows the non-linear phenomena. The dispersion shows the transition from negative to positive in two different intervals. Initially the slope is negative then positive and then repeated. This means that the usual super luminal to subluminal phenomena are observed i.e. the behaviors of fast to slow  and vise versa.

\begin{figure} [h] \label{fig4}
{\includegraphics[width=0.9\columnwidth, height=0.6\columnwidth]{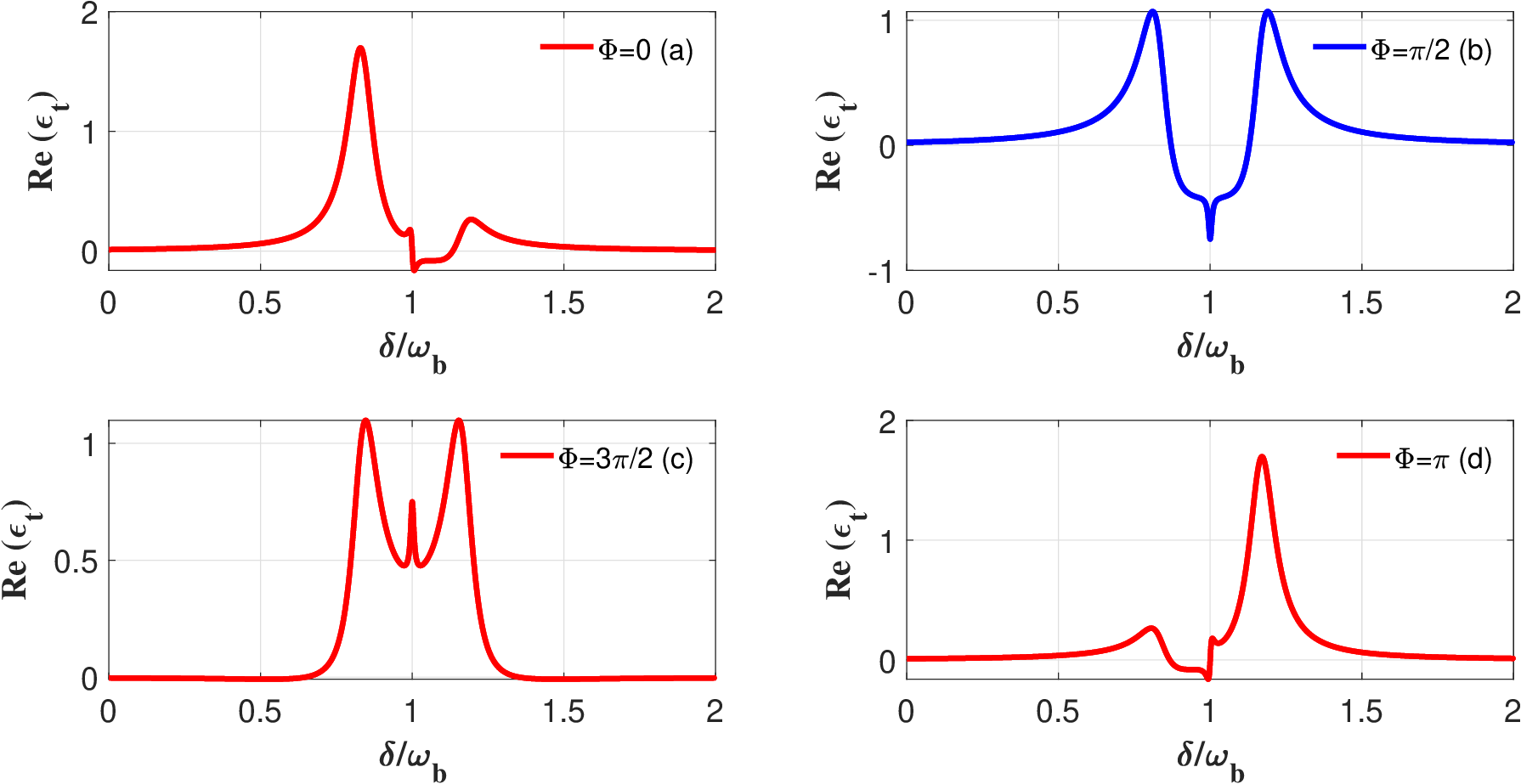}}
\caption{The real part of Eq.(\hyperref[10]{10}) for $|\frac{\varepsilon_a}{\varepsilon_p}|=1$. The remaining parameters are as in Fig \hyperref[fig2]{2}.}
\end{figure}

Fig. \hyperref[fig4]{4} shows the absorption spectrum of the output field for $|\varepsilon_a/\varepsilon_p|=1$ at several values of the relative phase.

\noindent
The spectrum generally exhibits a symmetric MIT profile with a transparency window centered at resonance.  At $0$ and $\pi$ the profile is not symmetric. However, at $\phi=3\pi/2$ (Fig. \hyperref[fig4]{4(c)}), this transparency window splits into two, accompanied by the emergence of a small asymmetric peak. This spectral feature can be interpreted as a Fano-like resonance, which commonly arises from interference between distinct excitation pathways.

\begin{figure} [h] \label{fig5}
{\includegraphics[width=0.9\columnwidth, height=0.6\columnwidth]{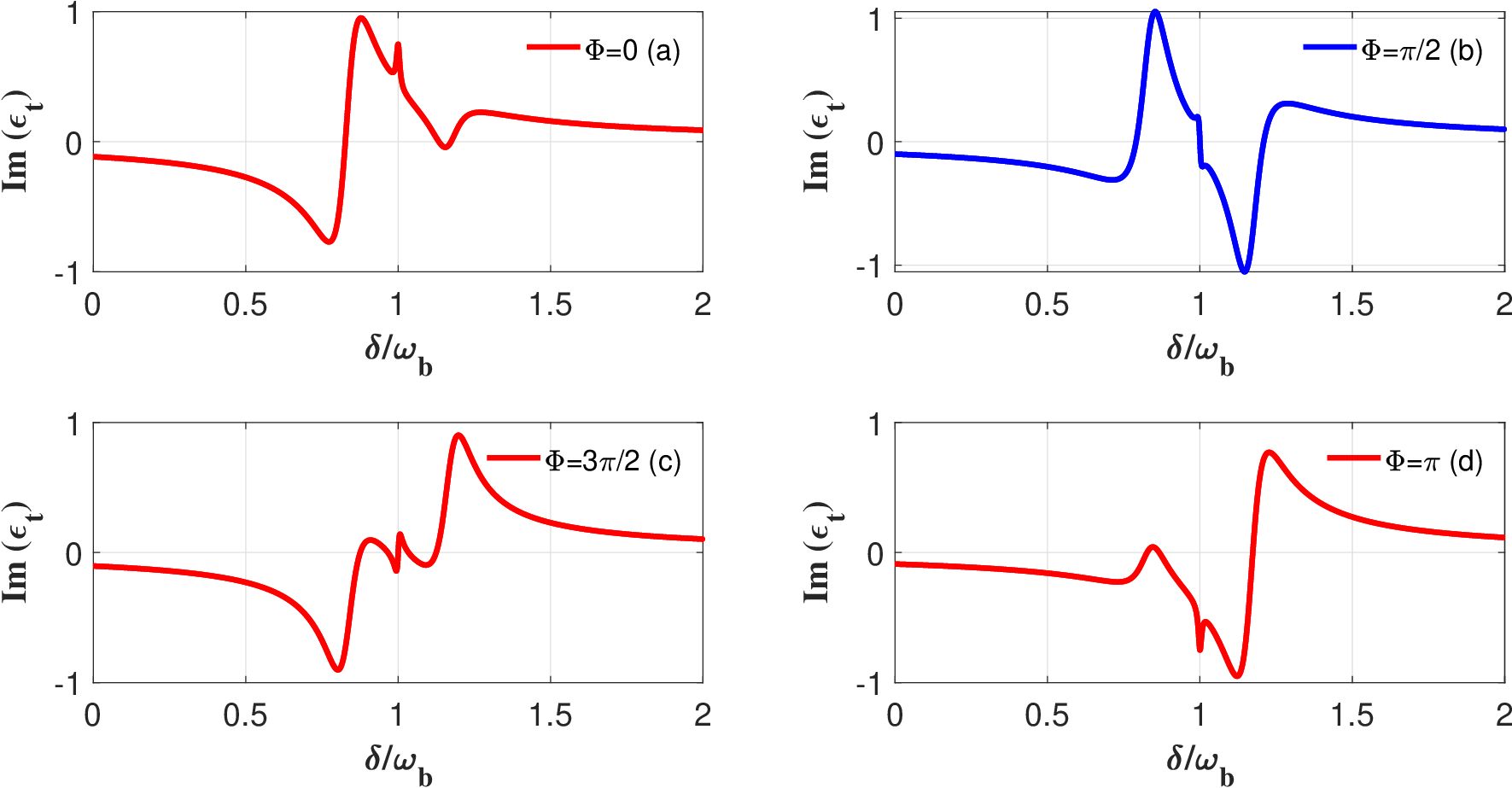}}
\caption{The imaginary part of Eq.(\hyperref[10]{10}) for $|\frac{\varepsilon_a}{\varepsilon_p}|=1$. The remaining parameters are as in Fig \hyperref[fig2]{2}.}
\end{figure}

The shape of the Fano resonance is distinctly different from the symmetric resonance curves in the EIT, MIT, and OMIT windows. The physical origin of the Fano resonance in systems having photon and magnon interactions has been explained as due to the presence of nonresonant interactions \cite{amghar2025generated}. This is because the cavity field is built up by three coherent routes provided by the three coupled systems (the magnons, cavity, and phonon modes), which interfere with each other. Fig. \hyperref[fig5]{5} shows the dispersion for the same parameters.

\begin{figure} [h] \label{fig6}
{\includegraphics[width=0.9\columnwidth, height=0.6\columnwidth]{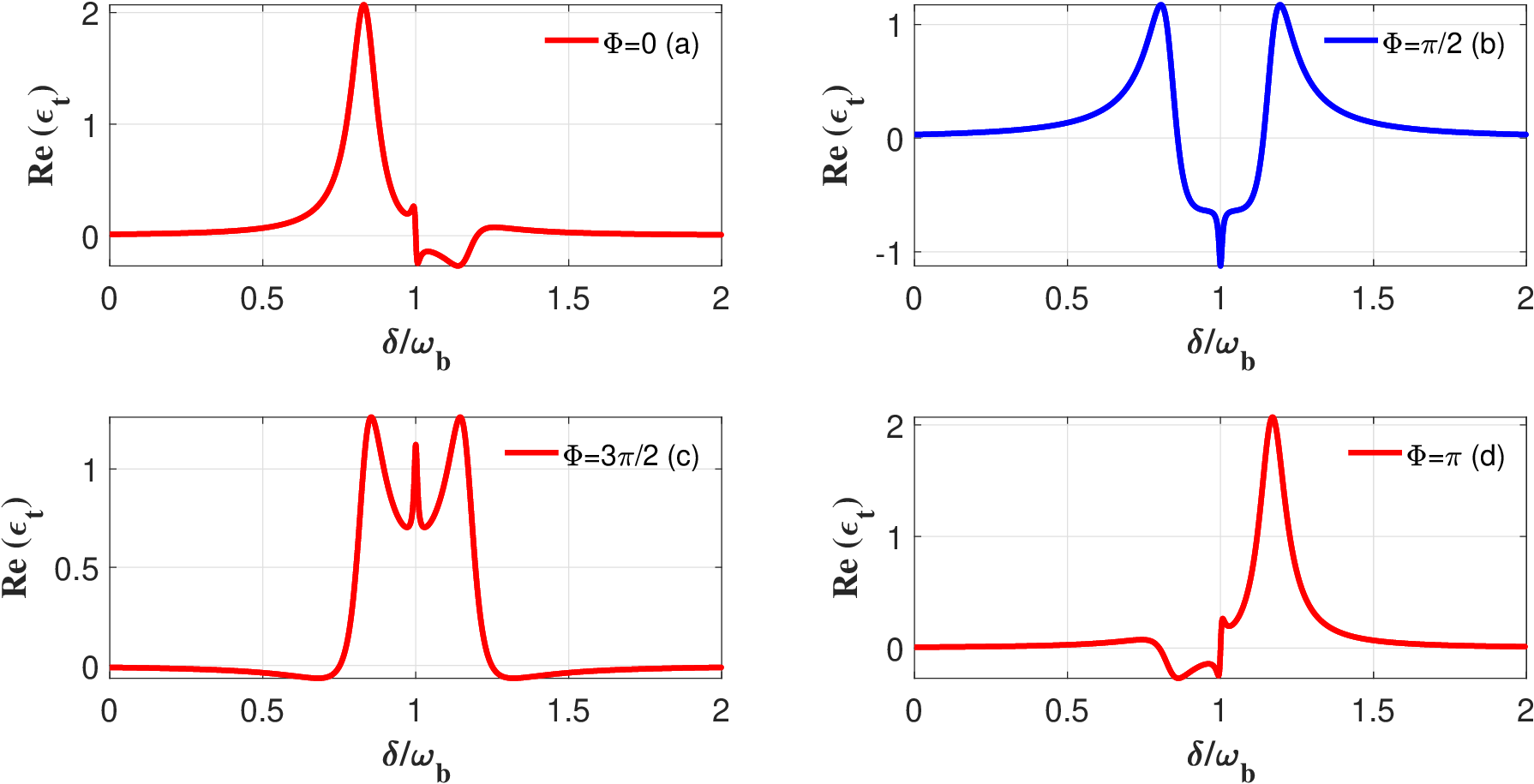}}
\caption{The real part of Eq.(\hyperref[10]{10}) for $|\frac{\varepsilon_a}{\varepsilon_p}|=1.5$. The remaining parameters are as in Fig \hyperref[fig2]{2}.}
\end{figure}

\noindent
The asymmetric Fano shapes can also be observed in Fig. \hyperref[fig6]{6(c)} ($|\frac{\varepsilon_a}{\varepsilon_p}|=1.5$) for the same phase. In Fig. \hyperref[fig4]{4(b)} and Fig. \hyperref[fig6]{6(b)} the process is reversed in $\phi=\pi/2$. At resonance the system shows an anti-Fano peak.

\begin{figure} [h] \label{fig7}
{\includegraphics[width=0.9\columnwidth, height=0.6\columnwidth]{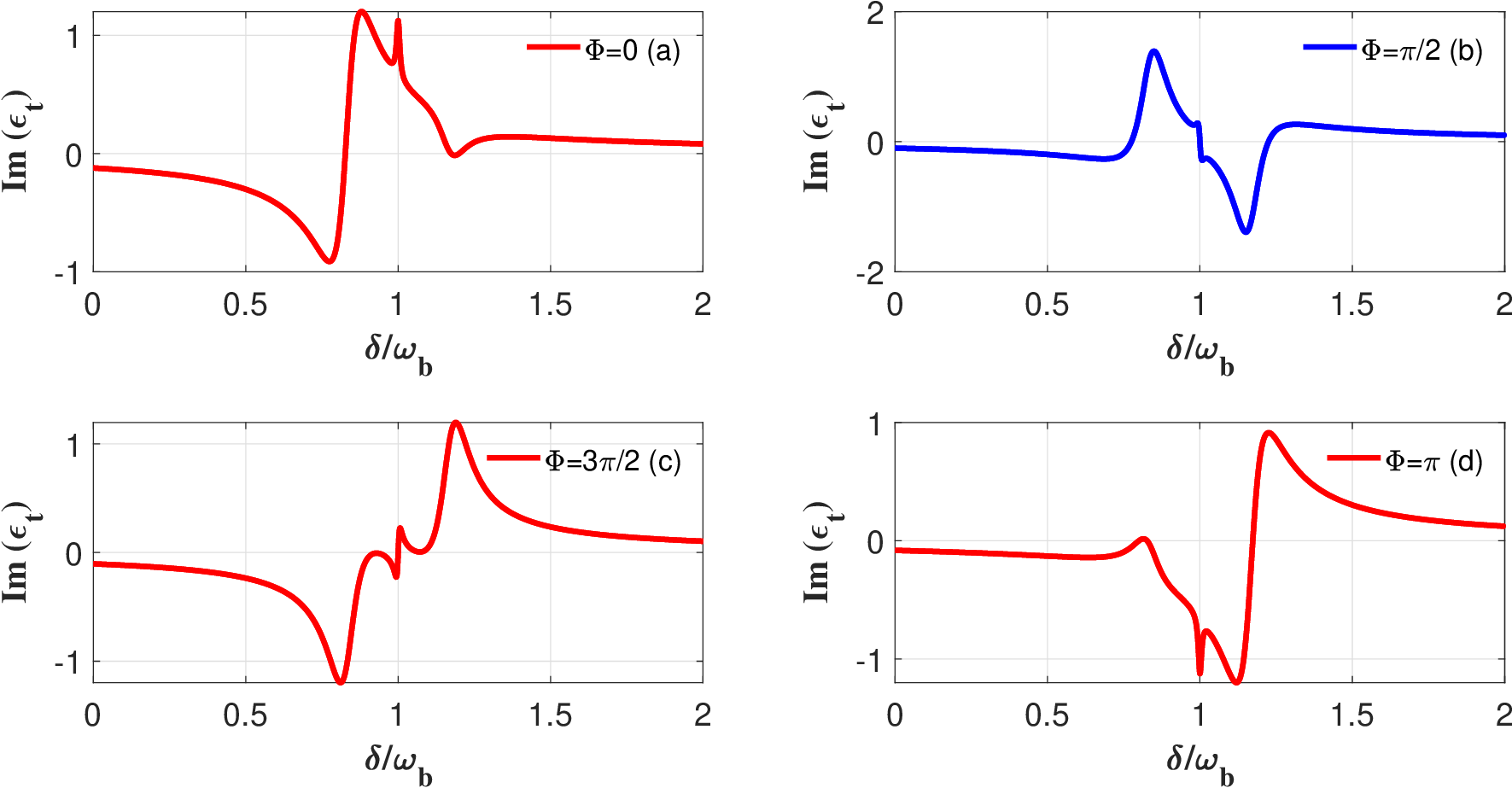}}
\caption{The imaginary part of Eq.(\hyperref[10]{10}) for $|\frac{\varepsilon_a}{\varepsilon_p}|=1.5$. The remaining parameters are as in Fig \hyperref[fig2]{2}.}
\end{figure}

Fig. \hyperref[fig7]{7} shows the dispersion for the same parameters.

The results above show that for $|\varepsilon_a/\varepsilon_p|<1$, the response remains close to the usual induced-transparency behavior, with only a weak dependence on the relative phase. We now discuss the regimes in which the mechanical-drive amplitude becomes comparable to or larger than the probe amplitude. When $|\varepsilon_a/\varepsilon_p|=1$, the two excitation pathways contribute with similar strength, making their interference more prominent. As a result, the relative phase has a much stronger influence on the spectral response and can produce asymmetric Fano-like features. This behavior becomes even more pronounced for $|\varepsilon_a/\varepsilon_p|>1$, where the mechanically driven pathway dominates and the probe response develops strong phase-dependent amplification and attenuation.

For $|\varepsilon_a/\varepsilon_p|\geq1$ (Figs.~\hyperref[fig4]{4}--\hyperref[fig7]{7}), the phase determines which side of the resonance is amplified. At $\phi=0$, amplification occurs on the lower-detuning side, $\delta/\omega_b<1$, while the upper-detuning side is attenuated. A phase shift of $\pi$ reverses this behavior, so that the lower-detuning side is attenuated and the upper-detuning side is amplified. At $\phi=\pi/2$, the system exhibits a gain-like response, whereas at $\phi=3\pi/2$, an asymmetric Fano-like absorption resonance appears (Figs.~\hyperref[fig4]{4(c)} and \hyperref[fig6]{6(c)}). The corresponding dispersive spectra (Figs.~\hyperref[fig5]{5} and \hyperref[fig7]{7}) show a characteristic transition near resonance under the same condition. These results show that the amplitude ratio determines the relative importance of the excitation pathways, while the phase controls their interference and thereby the resulting probe transmission.

\section {conclusions} \label{sec:conclusions}

We have theoretically investigated the phase-dependent probe response of a hybrid cavity-magnomechanical system comprising coupled cavity-photon, magnon, and mechanical modes. Using the linearized quantum Langevin equations together with input-output theory, we determined the absorptive and dispersive responses as functions of the relative phase $\phi$ and the amplitude ratio $|\varepsilon_a/\varepsilon_p|$ of the mechanical drive and probe field. For weak mechanical driving, $|\varepsilon_a/\varepsilon_p|<1$, the spectrum retains a nearly symmetric induced-transparency window near the mechanical resonance. As the mechanical-drive amplitude becomes comparable to or greater than the probe amplitude, interference between the direct and mechanically mediated excitation pathways strongly modifies the spectral response, enabling transitions and showing the transparency, enhanced absorption, and amplification.

A relative phase shift of $\pi$ reverses the spectral response, interchanging the amplified and attenuated sidebands on opposite sides of the resonance. The coherent magnon-photon interaction further modifies the interference landscape by splitting the transparency window, while destructive interference at selected phases produces asymmetric Fano-like absorption features and a corresponding transition in the dispersive response. These results establish the relative phase as an independent control parameter for manipulating coherent transport in hybrid cavity-magnonic systems, while the drive-amplitude ratio determines the strength of the phase-sensitive response. Such combined phase and amplitude control may provide a useful route toward reconfigurable microwave switching, filtering, amplification, and phase-sensitive sensing in hybrid magnonic devices.
\vspace{1cm}
\begin{acknowledgments}
K. Farooq acknowledges Higher Education Commission (HEC) of  Pakistan for Postdoc-Fellowship. R.d.T.  and Y. M. B are funded by project "Ronde Open Competitie XL" (file number OCENW.XL21.XL21.058) which is financed by the Dutch Research Council (NWO).
\end{acknowledgments}

\section*{Data Availability}
The data supporting the findings of this study are available from the corresponding author upon reasonable request.


\bibliography{apssamp}

\end{document}